%% file: main.tex
\documentclass[11pt,twocolumn,letterpaper]{article}

\usepackage[T1]{fontenc}
\usepackage{lmodern}
\usepackage{xeCJK}
\usepackage[letterpaper,left=0.75in,right=0.75in,top=0.70in,bottom=0.68in]{geometry}
\usepackage{microtype}
\usepackage{amsmath,amssymb}
\usepackage{graphicx,float}
\usepackage{booktabs,tabularx,array,multirow}
\usepackage[font=small,labelfont=bf,labelsep=period]{caption}
\usepackage{enumitem}
\usepackage{tikz}
\usetikzlibrary{arrows.meta,calc,fit,positioning}
\usepackage[numbers,sort&compress]{natbib}
\usepackage[colorlinks=true,allcolors=LinkIndigo]{hyperref}

\definecolor{Ink}{HTML}{222838}
\definecolor{Muted}{HTML}{495469}
\definecolor{Edge}{HTML}{B9C3D4}
\definecolor{Wash}{HTML}{F5F7FB}
\definecolor{Indigo}{HTML}{584D9E}
\definecolor{Lilac}{HTML}{EEEAF8}
\definecolor{Teal}{HTML}{216D73}
\definecolor{AquaWash}{HTML}{E7F3F2}
\definecolor{LinkIndigo}{HTML}{433682}

\hypersetup{
  pdftitle={MiguMusic V1.0: Full-Song Generation and Rearrangement via Dual-Codebook Modeling and Cascaded Acoustic Refinement},
  pdfsubject={Full-song generation with a dual-codebook tokenizer and two-stage flow matching}
}

\setlist{nosep,leftmargin=*}
\tikzset{
  flow/.style={-{Stealth[length=2.3mm,width=1.5mm]},line width=.70pt,draw=Muted},
  condition/.style={flow,densely dashed,draw=Teal},
  tile/.style={rounded corners=2.8pt,draw=Edge,fill=white,line width=.55pt,align=center},
  sem/.style={tile,draw=Indigo!55,fill=Lilac},
  ac/.style={tile,draw=Teal!55,fill=AquaWash},
  panel/.style={draw=Edge!85,fill=Wash,rounded corners=4pt,line width=.55pt},
  label/.style={font=\sffamily\bfseries\footnotesize,text=Ink,align=center},
  hint/.style={font=\sffamily\scriptsize,text=Muted,align=center}
}
\newcommand{\papertitle}{%
  MiguMusic V1.0: Full-Song Generation and Rearrangement\\
  via Dual-Codebook Modeling and Cascaded Acoustic Refinement%
}

\begin{document}
\twocolumn[%
\begin{center}
  {\includegraphics[height=.62cm]{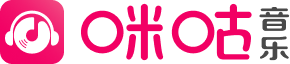}\par}
  \vspace{.11in}
  {\fontsize{16.5}{20}\selectfont\sffamily\bfseries\color{Ink}\papertitle\par}
  \vspace{.11in}
  {\small Migu Music, China Mobile\par}
\end{center}
\begin{minipage}{\textwidth}
  \small
  \noindent\textbf{Abstract.}
  Full-song generation from lyrics and style descriptions requires audio
  tokens that are predictable over long sequences yet retain enough acoustic
  detail for high-fidelity stereo synthesis. To meet both requirements, we
  introduce the Dual-Objective Music Tokenizer (DoMT), a dual-codebook codec jointly trained for next-token prediction and
  flow-matching reconstruction. DoMT represents musical content in a
  semantic stream and complementary acoustic detail in an aligned residual
  stream. Building on this alignment, a shared causal language model predicts
  both streams in parallel. We render the generated streams with two cascaded diffusion transformers. The first performs cross-domain reconstruction, using both discrete token streams to condition a flow from noise to a continuous stereo audio latent. The second performs in-domain refinement, starting from the noise-perturbed reconstruction and applying a learned flow within the same latent space to improve timbre, transients, and spatial detail. Feedback on rendered songs supports both preference optimization and iterative rearrangement. We combine scores from SongBench, CMI-RM, and AudioBox into a composite reward and use the resulting candidate rankings for offline direct preference optimization. For rearrangement, a music creation harness plans and renders candidate arrangements, then evaluates prompt adherence and musical quality separately. The harness uses this feedback to identify passages for revision, applies a masked chain of thought in ABC notation to guide the edits, and renders the revised arrangement for another round of evaluation. User selections, ratings, and edits inform subsequent updates to the workflow. On the Artificial Analysis music generation leaderboard, our model ranks close to Mureka V9.5.\looseness=-1\par
\end{minipage}
\vspace{.12in}
\input{figures/overview}
\vspace{.13in}
]

\input{sections/intro}
\input{sections/related}
\input{sections/method}

\input{sections/extensions}
\input{sections/evaluation}
\input{sections/conclusion}

\section*{Authors and Acknowledgments}
\noindent\textbf{Core Contributors\textsuperscript{*}}\par
\noindent Zongcai Du, Guilin Deng\textsuperscript{\textdagger}, Siyu Yang, Xin Gao,
Fubo Han, Zhan Zhang, Binzhe Fu, Yunhao Wang, Donglin Xie, Yan Lu,
Kaichang Cheng, and Linke Li.

\AddToHookNext{shipout/foreground}{%
  \put(\dimexpr 1in+\hoffset+\oddsidemargin\relax,
       \dimexpr -1in-\voffset-\topmargin-\headheight-\headsep-\textheight-\footskip\relax){%
    \makebox[0pt][l]{\footnotesize
      \textsuperscript{*}Equal contribution.\quad
      \textsuperscript{\textdagger}Project lead.}%
  }%
}

\smallskip
\noindent\textbf{Corresponding Authors}\par
\noindent Li Zhang, Qiang Fu, and Zhu Hong.

\smallskip
\noindent\textbf{Acknowledgments}\par
\noindent We thank Tao Yu, Chentao Song, and Yu Zhang of Tsinghua University for their support.

\clearpage
\begingroup
\fontsize{9.5}{11.2}\selectfont
\setlength{\bibsep}{2.5pt plus .8pt minus .6pt}
\bibliographystyle{unsrtnat}
\bibliography{references}
\endgroup
\appendix
\input{sections/appendix}
\end{document}

%% file: figures/overview.tex
\par\begingroup\centering
\resizebox{\textwidth}{!}{%
\begin{tikzpicture}[x=1cm,y=1cm]
  \path[use as bounding box] (0,0) rectangle (17.7,3.25);
  \draw[panel] (.04,1.36) rectangle (17.66,3.17);
  \draw[panel] (.04,.06) rectangle (17.66,1.18);
  \node[label,anchor=west] at (.30,2.89) {Full-song generation};
  \node[tile,label,minimum width=2.03cm,minimum height=.64cm] (prompt) at (1.57,2.15) {Lyrics\\and style};
  \node[tile,label,minimum width=2.46cm,minimum height=.64cm] (lm) at (4.36,2.15) {Delayed\\dual-head LM};
  \node[sem,hint,minimum width=2.04cm,minimum height=.36cm] (sem) at (7.27,2.43) {Semantic tokens};
  \node[ac,hint,minimum width=2.04cm,minimum height=.36cm] (ac) at (7.27,1.87) {Acoustic tokens};
  \node[tile,label,minimum width=2.08cm,minimum height=.64cm] (d1) at (10.03,2.15) {DiT1\\Cross-domain\\reconstruction};
  \node[ac,label,minimum width=1.92cm,minimum height=.64cm] (d2) at (12.97,2.15) {DiT2\\In-domain\\refinement};
  \node[tile,label,minimum width=2.19cm,minimum height=.64cm] (vae) at (15.98,2.15) {VAE decoder\\Stereo audio};
  \draw[flow] (prompt) -- (lm);
  \draw[flow] ([yshift=.12cm]lm.east) -- (sem.west);
  \draw[flow] ([yshift=-.12cm]lm.east) -- (ac.west);
  \draw[flow] (sem.east) -- ([yshift=.12cm]d1.west);
  \draw[flow] (ac.east) -- ([yshift=-.12cm]d1.west);
  \draw[flow] (d1) -- node[hint,above,inner sep=1pt] {$z_1$} (d2);
  \draw[flow] (d2) -- node[hint,above,inner sep=1pt] {$z_2$} (vae);
  \node[anchor=west,label] at (.30,.67) {Preference\\post-training};
  \node[tile,hint,minimum width=2.45cm,minimum height=.43cm] (dpo) at (4.36,.67) {Offline DPO};
  \node[tile,hint,minimum width=2.76cm,minimum height=.43cm] (pair) at (8.03,.67) {Same-prompt token pairs};
  \node[tile,hint,minimum width=2.62cm,minimum height=.43cm] (rm) at (12.08,.67) {Whole-song scoring};
  \draw[condition] (vae.south) |- (rm.east);
  \draw[condition] (rm) -- (pair);
  \draw[condition] (pair) -- (dpo);
  \draw[condition] (dpo.north) -- (lm.south);
\end{tikzpicture}%
}

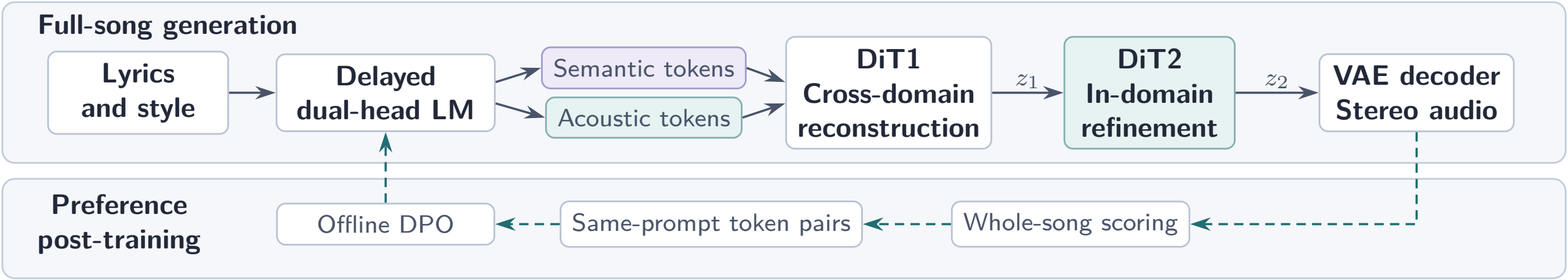
\captionof{figure}{Full-song generation and preference post-training.
The delayed language model emits two codec streams. DiT1 reconstructs
$z_1$, which is perturbed with noise to initialize DiT2.
The dashed path converts audio-level preferences into token-level
supervision.}
\label{fig:overview}
\par\endgroup

%% file: sections/intro.tex
\section{Introduction}
\label{sec:introduction}

A full-song generator must align vocals with the supplied lyrics, sustain coherent musical development across sections, and maintain a consistent stereo mix over several minutes. Token-based song models have advanced long-form generation~\cite{muse,heartmula}, while symbolic planning makes musical decisions such as melody and structure explicit~\cite{qwenmusic,yue2}. In a creative workflow, the generated song can also become the starting point for rearrangement. A creator may want to change the rhythm of a bridge while preserving its melody and the surrounding musical context. A system that supports both tasks must render complete songs and allow individual musical decisions to be revised in context.

Full-song generation and rearrangement share a token-to-audio pipeline. Its codec must produce tokens that a language model can predict over minutes of music and that an audio renderer can use to reconstruct a performance. A reconstruction objective measures fidelity to the input audio and provides no direct supervision for token predictability. Compact semantic tokens simplify the prediction problem while leaving more acoustic detail for the renderer to infer. We therefore introduce the Dual-Objective Music Tokenizer (DoMT), which jointly learns two codebooks under next-token prediction and flow-matching reconstruction objectives. Its semantic and acoustic residual streams operate on a shared temporal grid, with an orthogonality penalty encouraging them to carry complementary information. A one-frame delay on the acoustic stream lets two codebook-specific heads on a shared causal backbone predict the next semantic token and the current acoustic residual in parallel. The current frame's semantic token is already in context when its acoustic residual is predicted.

Rendering the two streams involves realizing the performance encoded by the tokens and recovering fine acoustic detail lost in quantization. DiT1 addresses cross-domain reconstruction by generating a continuous stereo latent conditioned on the discrete tokens. DiT2 addresses in-domain refinement by starting from the noise-perturbed reconstruction and learning a flow toward a high-quality reference in the same latent space. In a degradation-based training setup for DiT2, we simulate a range of input degradations before tokenization, including bandwidth limitation, lossy MP3 encoding, and multichannel audio compression. DiT1 reconstructs stereo latents from the resulting tokens, and we pair those latents with high-quality targets encoded from the corresponding original recordings. These pairs expose DiT2 to a variety of reconstruction artifacts, with the aim of improving its robustness to variations in first-stage reconstruction quality.

Once a candidate has been rendered, audio-level evaluation can guide both model training and creative revision. At training time, we combine SongBench Musicality, CMI-RM Quality, and AudioBox CE into a reward that ranks candidate songs and supplies preference pairs for offline direct preference optimization (DPO). During rearrangement, feedback must also identify what to change. A whole-song score can rank two versions of a track. To revise one of them, the system needs to know whether the issue lies in a particular passage, a creative constraint, or the rendering. For instance, a track can match the requested style and instrumentation while repeating its final chorus verbatim when the brief calls for a variation. A targeted revision needs to associate that finding with the final chorus and its variation requirement so that the rest of the musical plan can be carried forward.

Our Music Harness coordinates planning roles around a shared song specification that records creative constraints and the sections to which they apply. It renders multiple candidates, assesses prompt adherence and musical quality separately, and uses these assessments to identify what to revise. For score-level changes, a masked chain of thought in ABC notation guides edits using the surrounding musical context. The harness then renders the revised arrangement with the same generator and evaluates it again, turning a finding about the audio into an edit that can be checked in the next round.

In summary, we make three contributions to full-song generation and iterative rearrangement.
\begin{enumerate}
  \item \textbf{Dual-objective music tokenization.} DoMT jointly learns aligned semantic and acoustic residual codebooks for next-token prediction and flow-matching reconstruction.
  \item \textbf{Parallel generation and cascaded rendering.} We combine delayed dual-head prediction with a diffusion cascade for cross-domain reconstruction and in-domain acoustic refinement.
  \item \textbf{Evaluation-guided optimization and rearrangement.} We construct a composite whole-song reward that provides preference supervision for offline DPO and scores candidate songs in the Music Harness, where diagnostic feedback guides targeted revisions through masked ABC editing.
\end{enumerate}

%% file: sections/related.tex
\section{Related Work}
\label{sec:related}

\paragraph{Full-song generation and acoustic rendering.}
MusicLM and MusicGen established hierarchical and single-model approaches to text-conditioned music generation~\cite{musiclm,musicgen}. YuE and SongGen extend autoregressive modeling to lyrics-conditioned songs, while HeartMuLa and Muse pair song language models with music-specific codecs~\cite{yue,songgen,heartmula,muse}. ACE-Step~1.5, Qwen-Music, StepAudio~3 Music, and LeVo~2 separate musical planning from acoustic rendering~\cite{acestep15,qwenmusic,stepmusic,levo2}. Qwen-Music plans with melody tokens, and LeVo~2 predicts separate vocal and accompaniment streams in parallel from a mixed semantic plan. In score-conditioned singing, DiffSinger uses shallow diffusion, while DiTSinger scales a diffusion transformer with character-level alignment constraints~\cite{diffsinger,ditsinger}. For music audio, DiscoDiff refines codec embeddings in a second diffusion stage, SongBloom interleaves autoregressive sketching with diffusion refinement, and FullDiT uses full-song context to render imperfect tokens~\cite{discodiff,songbloom,fulldit}. Our cascade reconstructs a stereo latent from discrete tokens and directly refines it within the same latent space.

\paragraph{Music tokenization and sequence modeling.}
SoundStream, EnCodec, and DAC use residual vector quantization for audio compression~\cite{soundstream,encodec,dac}. X-Codec adds semantic supervision, while SemantiCodec and MuSeC separate semantic and acoustic information~\cite{xcodec,semanticodec,musec}. MuCodec combines music-specific features with flow-based decoding, and LLM-Codec adds future-token supervision to codec training~\cite{mucodec,llmcodec}. Multi-token prediction typically supervises several future positions of a sequence~\cite{mtp}. We jointly optimize next-token prediction and flow-matching reconstruction, then predict from two aligned codebooks at each autoregressive step. A one-frame acoustic delay preserves the dependency of each acoustic residual on its same-frame semantic token.

\paragraph{Song evaluation and controllable rearrangement.}
SongBench, Audiobox Aesthetics, and CMI-RM assess complementary aspects of musical and perceptual quality, while LeVo and LeVo~2 use preference signals for post-training~\cite{songbench,audiobox,cmirewardbench,levo,levo2}. MuseCritic learns multi-aspect song rewards from natural-language critiques~\cite{musecritic}. Music ControlNet and JASCO provide time-varying conditions, MusicGen-Style adds reference-audio conditioning, and MusicMagus edits audio attributes with diffusion~\cite{musiccontrolnet,jasco,musicgenstyle,musicmagus}. At the score level, the Anticipatory Music Transformer supports infilling, BeatEdit uses explicit edit operations, and YuE2 renders edited scores into full songs~\cite{anticipatorymusic,beatedit,yue2}. MusicAgent coordinates specialized tools for music tasks~\cite{musicagent}. Whole-song scores can rank candidates, while targeted revision also requires identifying which passage or creative constraint to change. Our Music Harness uses the composite reward that supports offline DPO to score candidates, then turns diagnostic feedback into targeted masked ABC edits.

%% file: sections/method.tex
\section{Method}
\label{sec:method}

MiguMusic V1.0 uses the same audio representation and renderer for full-song generation and rearrangement (Fig.~\ref{fig:overview}). DoMT represents a song as frame-aligned semantic and acoustic residual tokens. A delayed dual-head Music LM generates these streams from lyrics and style, and a cascaded renderer converts them to stereo audio. For rearrangement, the Music LM fills masked spans autoregressively using reordered audio context. Whole-song scoring provides preference supervision for the generator and also informs candidate selection in the Music Harness.

\subsection{Shared Semantic VAE}
\label{sec:semantic-vae}

The audio latent space needs to retain information useful for both reconstruction and downstream prediction. Our design is motivated by VA-VAE, which shows that the structure of the visual latent space affects the trainability of diffusion transformers~\cite{vavae}. We pretrain an in-house stereo Semantic VAE using the Stable Audio framework~\cite{stableaudio}. We augment the base objective with Chroma, interaural level difference (ILD), and speaker-identity contrastive supervision to preserve pitch-class structure, stereo level cues, and vocal timbre, respectively.
\begin{equation}
 \begin{aligned}
 \mathcal L_{\mathrm{VAE}}={}&\mathcal L_{\mathrm{base}}
 +\lambda_{\mathrm{chr}}\mathcal L_{\mathrm{Chroma}}\\
 &+\lambda_{\mathrm{ild}}\mathcal L_{\mathrm{ILD}}
 +\lambda_{\mathrm{spk}}\mathcal L_{\mathrm{spk}}.
 \end{aligned}
 \label{eq:semantic-vae}
\end{equation}
The base objective $\mathcal L_{\mathrm{base}}$ combines spectral reconstruction, adversarial and discriminator feature-matching losses, and KL regularization of the latent posterior toward a standard Gaussian prior.

\paragraph{Chroma and stereo level supervision.}
Inspired by the feature supervision in SAME~\cite{same}, we use Chroma and ILD targets during VAE pretraining. Chroma summarizes the spectral energy in each frame by pitch class, encouraging the latent representation to retain harmonic information. For frame $t$ and frequency band $b$, the ILD target is $\Delta_{t,b}=\ell^{\mathrm{L}}_{t,b}-\ell^{\mathrm{R}}_{t,b}$, where $\ell^{\mathrm{L}}_{t,b}$ and $\ell^{\mathrm{R}}_{t,b}$ are the log levels of the two channels. This target supervises the frequency-dependent left--right balance that contributes to the stereo image.

\paragraph{Speaker-identity contrastive supervision.}
For each item $i$ in a minibatch of size $B$, let $z_i=E_\phi(x_i)$ be its VAE latent sequence. We pool $z_i$ over time and apply an MLP projection head to obtain $\mathbf v_i$ in the speaker-timbre embedding space. We pair $\mathbf v_i$ with the corresponding embedding $\mathbf e_i$ and use the other embeddings in the minibatch as negatives. The contrastive loss is
\begin{equation}
 \mathcal L_{\mathrm{spk}}=-\frac{1}{B}\sum_{i=1}^{B}
 \log\frac{\exp\!\left(\operatorname{sim}(\mathbf v_i,\mathbf e_i)/\tau\right)}
 {\sum_{j=1}^{B}\exp\!\left(\operatorname{sim}(\mathbf v_i,\mathbf e_j)/\tau\right)},
 \label{eq:spk-contrastive}
\end{equation}
Here $\operatorname{sim}$ denotes cosine similarity and $\tau$ is the temperature.

Let $E_\phi$ and $D_\phi$ denote the pretrained encoder and decoder. The acoustic branch of DoMT uses this pair for acoustic encoding and reconstruction. The renderer models latents in the space defined by the same $E_\phi$ and decodes the refined latent through the same $D_\phi$.

\input{figures/codec}

\subsection{DoMT Architecture and Training}
\label{sec:codec}

\paragraph{Single-stage codec learning.}
Following the staged tokenizer design of Qwen-Music~\cite{qwenmusic}, YuE2~\cite{yue2} develops its MERT2 semantic tokenizer through foundation pretraining, causal adaptation, and supervised fine-tuning, introducing the semantic codebook in a final quantization stage. Using continuous representations from the pretrained Qwen3-Omni audio encoder and Semantic VAE, we jointly learn both codebooks in a single codec-training stage. Next-token prediction and flow matching shape the same discrete representation for autoregressive modeling and latent reconstruction.

\paragraph{Quantization on a shared temporal grid.}
For a 48\,kHz stereo recording $x$, the semantic branch converts the input to 16\,kHz mono and extracts features with the frozen Qwen3-Omni audio encoder~\cite{qwenomni}. A projection and causal transformer produce features for semantic vector quantization. The acoustic branch encodes the stereo signal with $E_\phi$. It projects and temporally aligns the continuous VAE features with the semantic tokens, giving $h_{a,i}$ at frame $i$. Both streams operate on the same grid at approximately 13\,Hz (Fig.~\ref{fig:codec}).

Let $\mathbf q_s$ be the sequence of quantized semantic embeddings and $\mathbf h_a$ the temporally aligned acoustic features. Following the use of semantic features to guide audio quantization~\cite{xcodec}, we apply a Q-Former $F_{\mathrm{enc}}$ before acoustic quantization. The resulting acoustic features $\mathbf r_a$ are quantized by $Q_a$ to obtain acoustic codebook embeddings $\mathbf q_a$ and IDs $a_i$. A second Q-Former $F_{\mathrm{fuse}}$ combines the semantic and acoustic codebook embeddings.
\begin{equation}
 \begin{aligned}
  \mathbf r_a &= F_{\mathrm{enc}}(\mathbf h_a,\mathbf q_s),\\
  q_{a,i} &= Q_a(r_{a,i}), \qquad
  \mathbf u = F_{\mathrm{fuse}}(\mathbf q_s,\mathbf q_a).
 \end{aligned}
 \label{eq:codec-residual}
\end{equation}
For reconstruction with DoMT, the fused sequence $\mathbf u$ is mapped back to the native VAE grid and decoded with $D_\phi$. Each codebook contains 24,576 entries and achieves over 99\% utilization.

\paragraph{Autoregressive and generative supervision.}
A proxy LM initialized from Qwen3-0.6B supplies next-token supervision on the interleaved sequence $(s_1,a_1,s_2,a_2,\ldots)$. In parallel, a 0.2B-parameter proxy DiT is conditioned on the fused representation and supplies flow-matching supervision toward the continuous VAE latent of the same audio. The training objective for DoMT is
\begin{align}
 \mathcal L_{\mathrm{codec}}={}&
 \lambda_{\mathrm{VQ}}\mathcal L_{\mathrm{VQ}}
 +\lambda_{\mathrm{AR}}\mathcal L_{\mathrm{AR}}
 +\lambda_{\mathrm{FM}}\mathcal L_{\mathrm{FM}}\notag\\
 &+\lambda_{\perp}\mathcal L_{\perp}
 +\mathcal L_{\mathrm{aux}},
 \label{eq:codec-loss}
\end{align}
where the VQ loss applies to both codebooks, $\mathcal L_{\mathrm{AR}}$ is the interleaved next-token loss, $\mathcal L_{\mathrm{FM}}$ is a velocity regression loss, and $\mathcal L_{\mathrm{aux}}$ includes separate feature-matching losses. A semantic decoder and an acoustic decoder provide the reconstructions for these losses. Each reconstruction is compared with reference features of the corresponding modality. We minimize the squared cosine similarity between the quantized semantic and acoustic embeddings to encourage orthogonality between the two streams.
\begin{equation}
 \mathcal L_{\perp}=\mathbb E_i\!\left[
 \cos^2\!\left(q_{a,i},\operatorname{sg}(q_{s,i})\right)\right].
\end{equation}
Here $\operatorname{sg}$ is stop-gradient for the semantic reference in this term. The proxy objectives shape the token representation learned by DoMT. Full-song generation uses the separate models described below.

\subsection{Delayed Dual-Head Autoregression}
\label{sec:lm}

The Music LM generates two tokens per autoregressive backbone position while giving the acoustic head access to its same-frame semantic context. We delay the acoustic stream by one frame. Given lyrics and style conditioning $p$, the input at position $i$ combines the current semantic token and the preceding acoustic token. The shared causal backbone computes
\begin{equation}
 e_i=\frac{E(s_i)+E(a_{i-1})}{\sqrt 2},\qquad
 h_i=F_\theta(p,e_{\leq i}),
\end{equation}
where $E$ is the Music LM embedding table. Codebook-specific output heads predict the next semantic token and current acoustic residual in parallel.
\begin{equation}
 \begin{aligned}
 &p_\theta(s_{i+1},a_i\mid h_i)\\
 &\quad=p_{\theta,s}(s_{i+1}\mid h_i)\,
          p_{\theta,a}(a_i\mid h_i).
 \end{aligned}
 \label{eq:delayed-factorization}
\end{equation}
A delay symbol initializes the acoustic input. When the semantic head emits the end-of-audio symbol, the acoustic head emits the last valid residual, after which the streams are realigned. Training uses teacher forcing and cross-entropy over the valid target positions of each head. The schedule uses approximately one sequential backbone position per frame, compared with two for an interleaved stream with the same number of content tokens.

\subsection{Cascaded Stereo Rendering}
\label{sec:render}

\paragraph{DiT1: cross-domain reconstruction.}
DiT1 transfers the content of the discrete streams into a continuous stereo latent. The conditioning sequence $c$ is obtained by looking up the codebook embeddings, adding them framewise, and interpolating to the native time grid of the Semantic VAE. We train a conditional rectified flow~\cite{flo,dit} between Gaussian noise $\epsilon$ and $z=E_\phi(x)$ with the path $x_t=(1-t)z+t\epsilon$. The model regresses velocity $\epsilon-z$ given $x_t$, $t$, and $c$. Solving the flow from $t=1$ to $t=0$ gives the reconstructed latent $z_1$.

\paragraph{DiT2: in-domain refinement.}
DiT2 operates on a reconstructed performance in the same latent space. During training, we construct paired examples from an original recording $x$ and an acoustically degraded version of the same recording. Degradations include bandwidth restriction, lossy MP3 encoding, and multichannel audio compression. DoMT encodes the degraded signal, and DiT1 reconstructs $z_1$ from its two token streams. The high-quality target $z_{\mathrm{HQ}}=E_\phi(x)$ comes from the corresponding original audio. The pairs expose DiT2 to different first-stage artifacts while preserving song identity and temporal correspondence between the endpoints.

To improve generalization across first-stage reconstructions, we initialize the flow at $z_{\mathrm{init}}=z_1+\sigma\epsilon_2$, where $\epsilon_2$ is a unit-scale noise sample and $\sigma$ is fixed. The interpolation path and target velocity are
\begin{equation}
 \begin{aligned}
  x_t &= (1-t)z_{\mathrm{HQ}} + t z_{\mathrm{init}},\\
  v^\star &= z_{\mathrm{init}} - z_{\mathrm{HQ}}.
 \end{aligned}
 \label{eq:direct-refinement}
\end{equation}
DiT2 regresses $v^\star$ on valid latent frames. At inference, we use the same fixed noise scale, initialize the solver at $x_1=z_{\mathrm{init}}$, and integrate to $t=0$. DiT2 refines timbre, transients, and spatial detail from the performance established by DiT1, and $D_\phi$ decodes the refined latent $z_2$ to stereo audio.

\input{figures/harness}

\subsection{Whole-Song Reward and DPO}
\label{sec:preference}

\paragraph{Composite scoring.}
We score each rendered candidate $y$ using three complementary quantities: SongBench Musicality, AudioBox Content Enjoyment (CE), and CMI-RM Quality~\cite{songbench,audiobox,cmirewardbench}. Write these as $m_k(y)$ for $k\in\{\mathrm{SB},\mathrm{AB},\mathrm{CMI}\}$. We standardize each quantity to a common scale and combine them into a scalar score.
\begin{equation}
 R(y)=\sum_k w_k\,\frac{m_k(y)-\mu_k}{\sigma_k}.
 \label{eq:composite-reward}
\end{equation}
The normalization statistics $(\mu_k,\sigma_k)$ and weights $w_k$ are shared by offline preference construction and the Music Harness. We rank renders under the same lyrics and style condition and retain the Music LM token sequences associated with a preferred and a rejected render.

\paragraph{Preference optimization.}
For a prompt $p$ and a token pair $(\mathbf y^+,\mathbf y^-)$, let $\Delta_\theta(\mathbf y,p)=\log\pi_\theta(\mathbf y\mid p)-\log\pi_{\mathrm{ref}}(\mathbf y\mid p)$, where $\pi_{\mathrm{ref}}$ is fixed. The Music LM is updated by direct preference optimization~\cite{dpo}.
\begin{equation}
 \mathcal L_{\mathrm{DPO}}=-\log\sigma\!\left(\beta\left[
 \Delta_\theta(\mathbf y^+,p)-\Delta_\theta(\mathbf y^-,p)\right]\right).
\end{equation}
The sequence log probability sums the semantic and acoustic head log probabilities over their respective valid emission positions. Preference labels thus come from rendered audio, while optimization takes place in the Music LM token space.

%% file: figures/codec.tex
\begin{figure*}[tb]
  \centering
  \includegraphics[width=\textwidth]{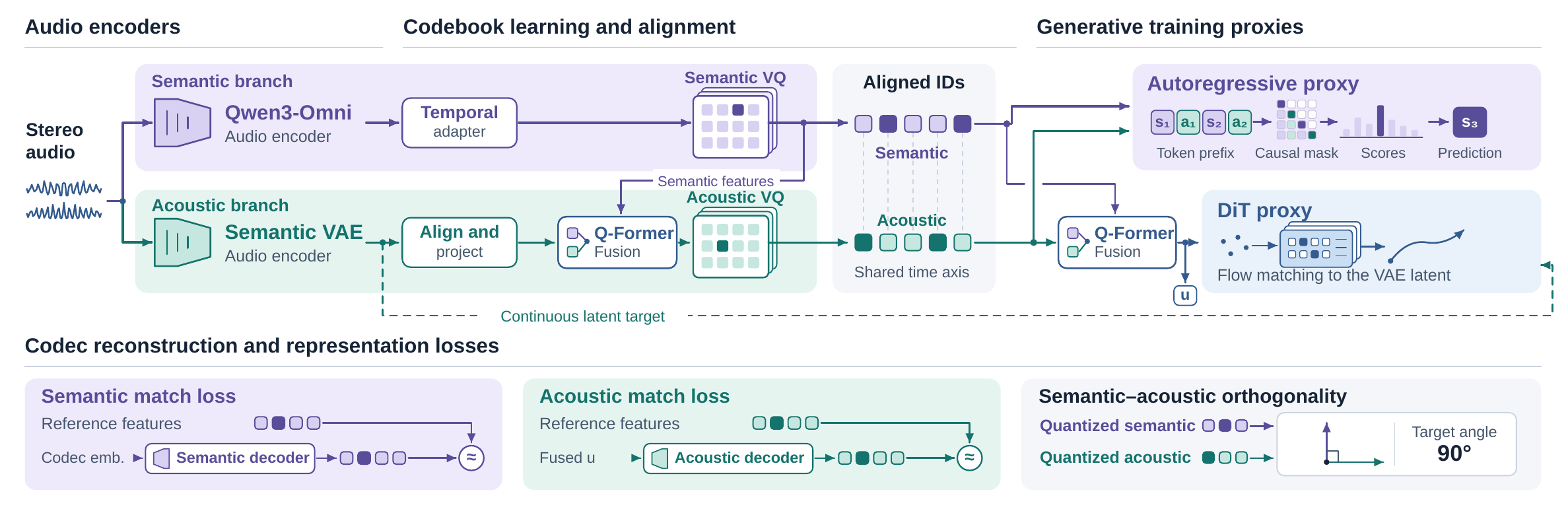}
  \caption{DoMT, a dual-codebook codec with Q-Former fusion. Q-Formers fuse
  features before acoustic quantization and fuse the quantized embeddings for reconstruction.
  Training supervision combines interleaved next-token prediction and
  latent flow matching. Separate semantic and acoustic decoders provide
  reconstructions for their respective feature-matching losses, alongside
  a squared-cosine penalty that encourages orthogonality between the
  quantized semantic and acoustic embeddings.}
  \label{fig:codec}
\end{figure*}

%% file: figures/harness.tex
\begin{figure*}[tb]
  \centering
  \includegraphics[width=\textwidth]{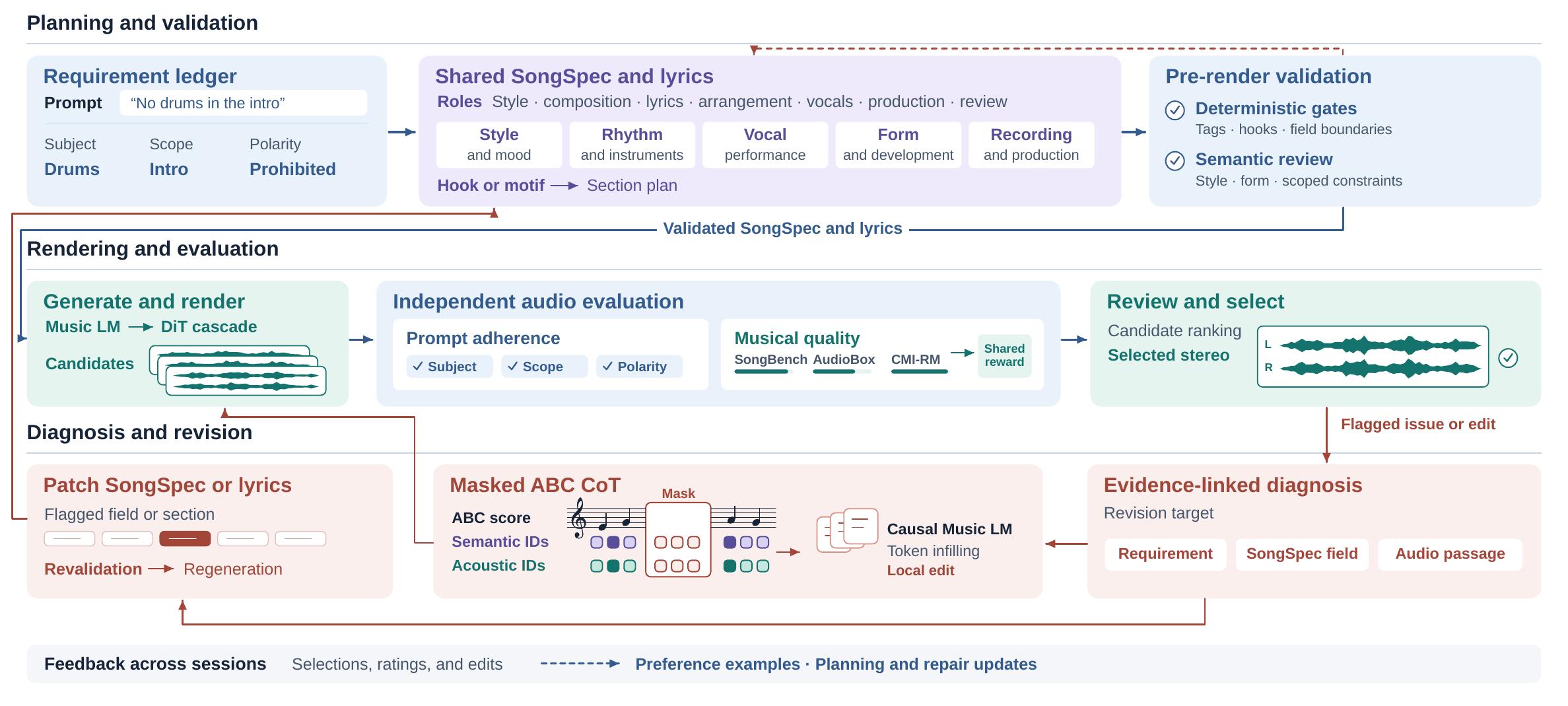}
  \caption{Music Harness for iterative song creation. A requirement ledger
  and shared SongSpec connect planning and validation. Separate adherence
  and quality assessments guide candidate selection and targeted revision.
  The inset illustrates ABC-guided autoregressive infilling of a masked audio span.}
  \label{fig:harness}
\end{figure*}

%% file: sections/extensions.tex
\subsection{Masked ABC CoT Editing}
\label{sec:extensions}
\label{sec:score-extension}

Given a source song, SheetSage2~\cite{sheetsage2} produces a time-aligned ABC score $B$, and DoMT encodes the audio as $\mathbf Y=(y_1,\ldots,y_T)$, where $y_i=(s_i,a_i)$ is the semantic--acoustic token pair at frame $i$. To edit frames $\ell$ through $r$, we replace $\mathbf Y_{\ell:r}$ with a single mask token $m$ and retain the surrounding audio. The ABC score can be masked independently to allow melodic variation or kept visible to guide the replacement melody.

During training, we condition the Music LM on the lyrics and the optionally masked ABC score, and order the audio tokens as
\[
  (\mathbf Y_{<\ell},\, m,\, \mathbf Y_{>r},\, \mathbf Y_{\ell:r},\, \mathrm{EOS}).
\]
Appending the target after both context spans makes the preceding and following audio available to the model under causal attention. The end-of-sequence token $\mathrm{EOS}$ marks the end of the target span.

At inference, the model generates a replacement autoregressively from the edited lyrics, the score input, and the reordered audio context. Generation stops at $\mathrm{EOS}$, allowing the replacement length to vary. We insert the generated pairs at the mask position and render the restored sequence in stereo with the cascaded DiT renderer. For reference-melody-conditioned full-song generation, a single mask replaces the entire audio sequence, and the visible ABC score and lyrics guide generation.

\subsection{Structured Music Annotation}
\label{sec:music-annotation}

We annotate music recordings with five fields covering style and mood, rhythm and instrumentation, vocal performance, form and development, and recording and production. These fields support analysis of the corpus by attribute and comparisons across subsets of songs. The Music Harness uses the same schema in its \texttt{SongSpec} to describe the desired attributes of a new song. During review, the shared schema helps map a finding to the field that needs revision, such as vocal delivery in a chorus, while preserving fields that have passed validation.

\subsection{Music Harness for Iterative Creation}
\label{sec:harness}

The Music Harness organizes each song plan into the five \texttt{SongSpec} fields defined in Section~\ref{sec:music-annotation} and uses that plan to guide validation, candidate generation, and targeted revision (Fig.~\ref{fig:harness}). A shared requirement ledger links the user brief to the planned song, the rendered audio, and the changes made in each round.

\paragraph{Traceable creative planning.}
The Harness parses the brief into atomic requirements. Each ledger entry records the original prompt span, the affected subject, its scope, and whether it is required or prohibited. For example, a prohibition on drums in the introduction is attached to that section. Unspecified attributes remain open to creative decisions. The Harness routes planning tasks and passes intermediate artifacts among specialist roles for style, composition, lyrics, arrangement, vocal design, production, and final review. These roles work from the same brief to write the lyrics and populate the relevant \texttt{SongSpec} fields. When the form calls for a hook, the planner establishes the hook and chorus before expanding the lyrics and section plan. It specifies where the hook returns and how later sections vary or resolve it. For songs without a conventional chorus, the planner can use a recurring musical motif to link sections.

\paragraph{Pre-render validation.}
Deterministic checks verify section tags, empty or missing sections, required hook recurrence, and field boundaries. Semantic review checks style and structural coherence and traces the lyrics and each \texttt{SongSpec} field back to ledger evidence to identify omissions, unintended additions, or scope conflicts. Repairs update the flagged fields or lyric sections and preserve validated content. The updated specification is revalidated before the Music LM and DiT cascade generate and render multiple candidates.

\paragraph{Independent audio evaluation.}
Audio-language judges based on Qwen3-Omni and Music Flamingo~\cite{qwenomni,musicflamingo} assess prompt adherence against the scoped requirements in the ledger. Musical quality is assessed separately using the shared whole-song reward in Eq.~\ref{eq:composite-reward}. Both assessments inform candidate selection. The Harness traces adherence findings to the original requirement and, where applicable, to the affected \texttt{SongSpec} field, lyric section, or audio interval. When a candidate fails an adherence check, the Harness uses this feedback to guide a targeted revision, then renders and reevaluates the candidate. The cycle ends when a candidate meets the applicable requirements or the retry budget is exhausted.

\paragraph{Evidence-linked revision.}
A diagnosis can trigger a localized update to the lyrics or \texttt{SongSpec}, followed by revalidation and regeneration. For a time-localized audio edit, the Harness invokes the Masked ABC editor in Section~\ref{sec:score-extension}. It masks the target audio span and selects the ABC mask according to the requested melodic constraints. Selections, ratings, and edit records can provide preference examples. The Harness can also distill effective repair procedures into reusable \emph{skills} that specify when and how to apply a revision. These skills guide planning and repair in later sessions.

%% file: sections/evaluation.tex
\section{Experiments}
\label{sec:evaluation}

We evaluate reference reconstruction, autoregressive token prediction, and full-song listening preference. The internal comparisons test the contributions of DoMT, DiT2, reward-based post-training, and the Music Harness. The Artificial Analysis leaderboard provides a separate end-to-end evaluation.

\subsection{Experimental Setup}
\label{sec:experimental-setup}

\paragraph{Models.}
The Semantic VAE has 1B parameters and operates at a latent frame rate of 25~Hz. We initialize the Music LM from Qwen3-8B. DiT1 and DiT2 each have 1B parameters.

\paragraph{Data and evaluation.}
We train on approximately 200,000 hours of internally collected music curated through cleaning and quality filtering. We use the open-weight Qwen3-Omni model~\cite{qwenomni} to produce the five-field annotations described in Section~\ref{sec:music-annotation}. Our internal benchmark supports objective metric evaluation and subjective listening tests. We group its 50 prompts into 15 broad style families by primary requested genre (Appendix~\ref{app:benchmark}).

\paragraph{Auxiliary objective weighting.}
We apply the same empirical rule across training stages that use auxiliary objectives. We set each auxiliary coefficient so that the gradient norm of its weighted objective is approximately one tenth of that of the main objective on the parameters shared by the two objectives.

\subsection{Music Reconstruction}
\label{sec:codec-experiment}
\label{sec:dit-experiment}

We use each high-quality recording as the encoder input and evaluation reference. We train two DiT1 renderers with the same 1B configuration and audio training set, conditioning one on MuCodec~\cite{mucodec} tokens and the other on DoMT tokens. This replaces MuCodec's smaller native renderer. To evaluate refinement, we decode the same DoMT DiT1 latent with and without DiT2, using the same waveform decoder. Appendix~\ref{app:reconstruction} details the protocol.

\begin{table}[tb]
  \centering
  \small
  \caption{Reconstruction with matched DiT1 capacity and training data. Log-Mel and log-STFT errors are in dB. Bold indicates the best result.}
  \label{tab:reconstruction}
  \setlength{\tabcolsep}{3.2pt}
  \renewcommand{\arraystretch}{1.18}
  \begin{tabularx}{\columnwidth}{@{}>{\raggedright\arraybackslash}Xrrr@{}}
    \toprule
      & \multicolumn{1}{c}{MuCodec} & \multicolumn{2}{c}{DoMT} \\
    \cmidrule(lr){2-2}\cmidrule(l){3-4}
    \textbf{Metric} & \multicolumn{1}{c}{DiT1} & \multicolumn{1}{c}{DiT1} & \multicolumn{1}{c}{DiT1 + DiT2} \\
    \midrule
    Log-Mel MAE $\downarrow$ & 4.258 & 3.796 & \textbf{3.400} \\
    Log-Mel RMSE $\downarrow$ & 6.065 & 5.760 & \textbf{5.641} \\
    Log-STFT MAE $\downarrow$ & 4.636 & 4.280 & \textbf{4.007} \\
    Log-STFT cosine $\uparrow$ & 0.99347 & 0.99423 & \textbf{0.99458} \\
    MR-STFT $\downarrow$ & 2.681 & 2.356 & \textbf{2.255} \\
    WavLM cosine $\uparrow$ & 0.57733 & 0.61777 & \textbf{0.64330} \\
    \bottomrule
  \end{tabularx}
\end{table}

With matched renderer capacity and training data, DoMT improves all six metrics over MuCodec (Table~\ref{tab:reconstruction}). Log-Mel MAE decreases from 4.258 to 3.796~dB, and WavLM cosine increases from 0.57733 to 0.61777. Refining the same DoMT reconstruction with DiT2 further improves all six metrics, lowering Log-Mel MAE by another 10.4\% and increasing WavLM cosine to 0.64330.

\subsection{Token Predictability}
\label{sec:token-predictability}

We evaluate next-token prediction with teacher forcing. Per-token perplexity (PPL) is the exponential of the mean negative log-likelihood over valid target tokens. Accuracy is the fraction of targets correctly predicted at rank one. These metrics characterize predictability under each tokenization and depend on the vocabulary and token rate.

\begin{table}[tb]
  \centering
  \small
  \caption{Per-token perplexity and top-1 accuracy on the training and evaluation splits.}
  \label{tab:token-predictability}
  \setlength{\tabcolsep}{3.5pt}
  \begin{tabularx}{\columnwidth}{@{}Xrrrr@{}}
    \toprule
    & \multicolumn{2}{c}{PPL $\downarrow$} & \multicolumn{2}{c}{Accuracy (\%) $\uparrow$} \\
    \cmidrule(lr){2-3}\cmidrule(l){4-5}
    Configuration & Train & Eval & Train & Eval \\
    \midrule
    MuCodec & 25.33 & 25.15 & 27.52 & 27.96 \\
    DoMT (interleaved) & \textbf{19.78} & \textbf{19.57} & 31.74 & 31.62 \\
    DoMT (dual-head) & 19.98 & 19.84 & \textbf{31.80} & \textbf{31.75} \\
    \bottomrule
  \end{tabularx}
\end{table}

With interleaved prediction, DoMT reduces evaluation PPL from 25.15 to 19.57 and raises top-1 accuracy from 27.96\% to 31.62\% (Table~\ref{tab:token-predictability}). On the same DoMT tokens, delayed dual-head prediction (Section~\ref{sec:lm}) halves the number of autoregressive backbone positions per frame. Accuracy rises slightly to 31.75\%, while PPL increases to 19.84.

\subsection{Pairwise Listening Evaluation}
\label{sec:dpo-experiment}

We use separate pairwise listening comparisons to assess composite-reward DPO and the Music Harness. For DPO, we compare the post-DPO and base policies under the same lyric and style conditions with the renderer held fixed. For the Harness, we compare Harness-assisted outputs with direct generation. In each comparison, Good (G) favors the variant, Same (S) denotes a tie, and Bad (B) favors the baseline. We report the win rate among decisive judgments as $G/(G+B)$.

\input{figures/dpo-wins}

Composite-reward DPO wins 274 of 504 decisive judgments (54.37\%), and the Harness wins 177 of 336 (52.68\%). Ties account for 10.16\% and 16.00\% of all judgments, respectively (Fig.~\ref{fig:gsb-preference}). The DPO comparison measures the effect of post-training, and the Harness comparison captures the combined effect of planning, candidate evaluation, and targeted revision.

\begin{figure*}[t]
  \centering
  \includegraphics[width=0.70\textwidth]{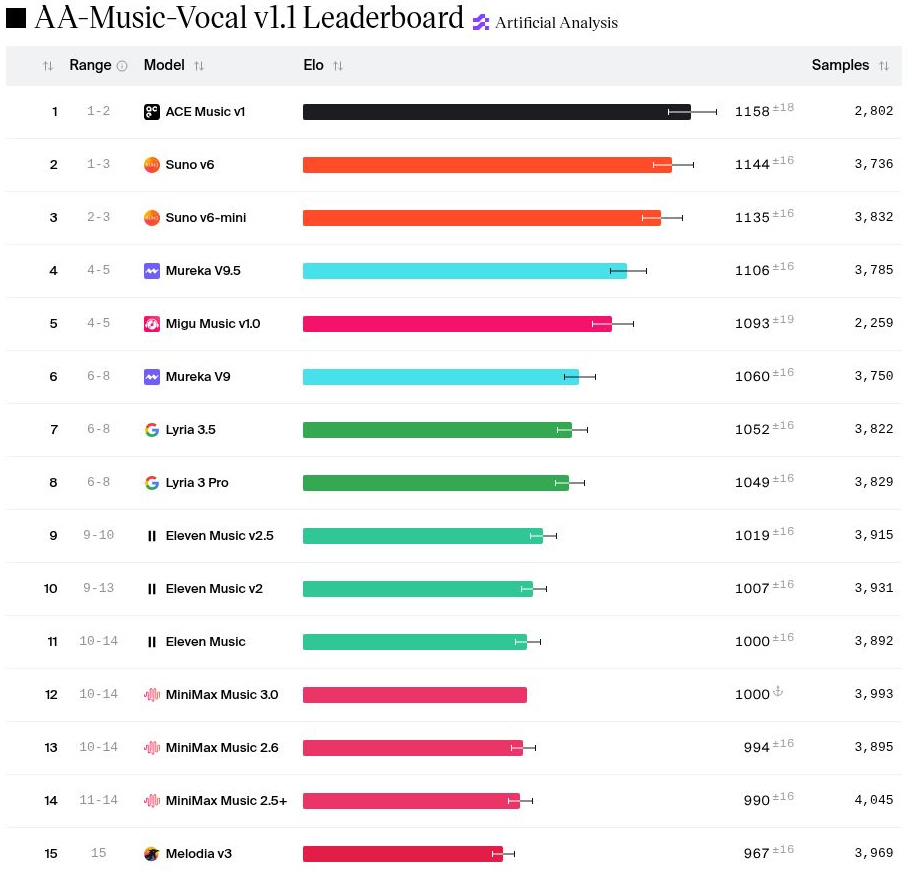}
  \caption{Complete standings on the Artificial Analysis AA-Music-Vocal v1.1 leaderboard, captured on 1 December 2026~\cite{aa-music-vocal}.}
  \label{fig:aa-music-vocal}
\end{figure*}

\subsection{Artificial Analysis Leaderboard}
\label{sec:song-benchmark}

AA-Music-Vocal v1.1 derives Elo-style ratings from blind pairwise listening on common prompts. Systems generate their own lyrics and vocals~\cite{aa-music-methodology}. For this evaluation, the Music Harness is limited to input prompt refinement. We generate one song per prompt and submit it as rendered. In the 1 December 2026 snapshot (Fig.~\ref{fig:aa-music-vocal}), MiguMusic V1.0 ranks fifth ($1093\pm19$), 13 Elo points behind fourth-ranked Mureka V9.5 ($1106\pm16$). Their 95\% confidence intervals overlap, and both have an estimated rank range of 4--5~\cite{aa-music-vocal}.

%% file: figures/dpo-wins.tex
\begin{figure}[tb]
  \centering
  \begin{tikzpicture}[x=.00955\columnwidth,y=1.16cm,font=\sffamily\footnotesize]
    \definecolor{GsbWin}{HTML}{277A77}
    \definecolor{GsbTie}{HTML}{EAE0CA}
    \definecolor{GsbLoss}{HTML}{D7DEEB}
    \foreach \x/\key/\shade in {0/Variant preferred/GsbWin,39/Tie/GsbTie,55/Baseline preferred/GsbLoss} {
      \fill[\shade,rounded corners=.6pt] (\x,2.83) rectangle ++(3.6,.115);
      \node[anchor=west,inner sep=0pt,text=Muted] at ({\x+5},2.8875) {\key};
    }
    \foreach \x in {0,25,50,75,100} {
      \draw[Edge!85,line width=.4pt] (\x,.29) -- (\x,.37);
    }
    \node[anchor=north west,inner sep=0pt,text=Muted] at (0,.21) {0\%};
    \foreach \x in {25,50,75} {
      \node[anchor=north,inner sep=0pt,text=Muted] at (\x,.21) {\x\%};
    }
    \node[anchor=north east,inner sep=0pt,text=Muted] at (100,.21) {100\%};
    \draw[Edge!85,line width=.4pt] (0,.29) -- (100,.29);
    \foreach \name/\win/\tie/\loss/\decisive/\y in {
        {Composite-reward DPO}/48.84/10.16/41.00/54.37/1.92,
        {Music Harness}/44.25/16.00/39.75/52.68/.65} {
      \node[anchor=west,inner sep=0pt,text=Ink,font=\sffamily\bfseries\footnotesize] at (0,{\y+.52}) {\name};
      \node[anchor=east,inner sep=0pt,text=GsbWin] at (100,{\y+.52}) {\textbf{\decisive\%} decisive wins};
      \fill[GsbWin] (0,\y) rectangle (\win,{\y+.35});
      \fill[GsbTie] (\win,\y) rectangle ({\win+\tie},{\y+.35});
      \fill[GsbLoss] ({\win+\tie},\y) rectangle (100,{\y+.35});
      \node[text=white,font=\sffamily\bfseries\footnotesize] at ({\win/2},{\y+.175}) {\win\%};
      \node[text=Ink,font=\sffamily\scriptsize,inner sep=0pt] at ({\win+\tie/2},{\y+.175}) {\tie\%};
      \node[text=Ink] at ({100-\loss/2},{\y+.175}) {\loss\%};
    }
  \end{tikzpicture}
  \caption{Pairwise listening judgments. Bars include ties. Decisive win rates exclude ties. Win/tie/loss counts are 274/57/230 for DPO and 177/64/159 for the Music Harness.}
  \label{fig:gsb-preference}
\end{figure}

%% file: sections/conclusion.tex
\newpage
\section{Limitations and Conclusion}
\label{sec:conclusion}

\noindent\textbf{Training scale.} Qwen-Music-LLM reports over five million training hours~\cite{qwenmusic}, more than an order of magnitude above our approximately 200,000 hours. The gains from scaling across languages and styles remain to be measured.

\noindent\textbf{Post-training.} We evaluate offline DPO. Whether online reinforcement learning with Group Relative Policy Optimization (GRPO)~\cite{deepseekmath} improves musicality and instruction following remains open.

\noindent\textbf{Continuous generation.} ACE-Step 1.0 generates music directly in a continuous spectrogram latent space~\cite{acestep}. Comparing this approach with dual-codebook generation at comparable training budgets could establish its practical limits in acoustic fidelity, long-range coherence, and editability.

This work brings codec learning, autoregressive prediction, continuous
rendering, and preference alignment together for full-song generation.
Dual-objective training shapes a shared two-codebook representation,
one-frame delay enables two predictions at each backbone position,
and direct latent flow refines the output of a token-conditioned
reconstructor. Audio-level rewards provide same-prompt preferences for
language-model alignment. A symbolic score interface and an iterative
creation harness extend the resulting generator to editing and revision.

%% file: sections/appendix.tex
\section{Benchmark Style Prompts}
\label{app:benchmark}

The 50 prompts below reproduce the original style field, grouped by primary genre and indexed by benchmark ID. Each request also includes complete, section-tagged lyrics.

\newcommand{\benchmarkfamily}[1]{%
  \par\vspace{4pt}\noindent{\sffamily\bfseries\color{Teal}#1}\par\nobreak\vspace{1pt}%
}
\newcommand{\benchmarkstyle}[2]{%
  \noindent\fcolorbox{Edge!65}{Wash}{%
    \parbox[t]{\dimexpr\linewidth-2\fboxsep-2\fboxrule\relax}{%
      \raggedright\hangindent=1.85em\hangafter=1%
      \makebox[1.85em][l]{\sffamily\bfseries\color{Teal}#1}#2}}\par\vspace{1pt}%
}
\begingroup
\small
\setlength{\fboxsep}{2pt}
\setlength{\fboxrule}{.35pt}
\benchmarkfamily{Pop}
\benchmarkstyle{00}{Emotional pop ballad, warm and empowering, 96 BPM, reflective piano intro and swelling strings, clear emotive female vocal in Mandarin, drums building in chorus}
\benchmarkstyle{01}{Mandopop ballad with cinematic build, heartfelt and steadfast, 74 BPM, gentle piano and warm strings in verses, intimate close male vocal in Mandarin, full band and soaring harmonies in chorus}
\benchmarkstyle{02}{Sad pop ballad, regretful and introspective, 70 BPM, delicate piano and sorrowful violin, clear breathy female vocal in Mandarin, soft guitar fills}
\benchmarkstyle{03}{Bright modern C-pop ballad, nostalgic and tender, light mid-tempo swing at 92 BPM, gentle acoustic guitar and warm piano, intimate conversational male vocal in Mandarin}
\benchmarkstyle{04}{Relaxed acoustic pop, lazy and warm, 80 BPM gentle groove, soft piano and light brushed drums, mellow airy female vocal in Mandarin, cozy afternoon intimacy}
\benchmarkstyle{05}{Playful children's pop song, cheerful and innocent, 110 BPM bouncy 4/4, light acoustic guitar with xylophone and handclaps, bright child vocal in Mandarin, a raindrop's joyful journey to the sea}
\benchmarkstyle{06}{Mandopop ballad, nostalgic and tender, piano-driven with warm strings and gentle acoustic guitar, 72 BPM, clear breathy female vocal in Mandarin, intimate verses building into an emotional chorus}
\benchmarkstyle{07}{Mandarin teen pop, youthful and bright, fingerpicked acoustic guitar with light electro drums, hand claps and catchy synth melody, 112 BPM, clear energetic male vocal in Mandarin}
\benchmarkfamily{Folk}
\benchmarkstyle{08}{Acoustic folk, nostalgic and tranquil, 92 BPM, fingerpicked acoustic guitar and gentle flute, warm male vocal in Mandarin}
\benchmarkstyle{09}{Acoustic folk, bittersweet and resolved, 90 BPM, fingerpicked acoustic guitar and soft harmonica, warm clear female vocal in Mandarin, gentle strings in the chorus}
\benchmarkstyle{10}{Acoustic folk, nostalgic and lonely, 84 BPM, fingerpicked nylon guitar and soft cello, slightly husky male vocal in Mandarin, intimate room ambience}
\benchmarkstyle{11}{Acoustic folk, tender and sweet, 86 BPM, fingerpicked acoustic guitar and soft cajon, warm gentle male vocal in Mandarin, soft violin in the chorus}
\benchmarkstyle{12}{Chinese contemporary folk, poetic and wistful, fingerpicked acoustic guitar with sparse cello, slow free-flowing tempo around 70 BPM, hushed intimate baritone male vocal in Mandarin}
\benchmarkstyle{13}{Chinese folk, nostalgic and tender, nylon-string acoustic guitar with gentle brushed drums, conversational unhurried tempo around 74 BPM, warm storytelling male vocal in Mandarin}
\benchmarkfamily{Electronic and dance}
\benchmarkstyle{14}{Liquid drum and bass, haunting and ethereal, 174 BPM rolling breakbeats and deep sub-bass, jazzy chords and atmospheric pads, airy soulful female vocal in Mandarin}
\benchmarkstyle{15}{Neon-drenched club electronic dance, 126 BPM four-on-the-floor, pounding sub-bass and razor-edged synth leads, breathy yet fierce female vocal in Mandarin with call-and-response energy, sweaty warehouse party atmosphere}
\benchmarkstyle{16}{Neon synthwave dance-pop, euphoric and dreamy, 124 BPM four-on-the-floor, retro analog synth leads and pulsing arpeggios, bright female vocal in Mandarin, glossy wide chorus with pumping bass}
\benchmarkstyle{17}{Industrial minimal electronic spoken word, 140 BPM, cold mechanical drum loop and deep bass pulse, metallic synth textures and distant ambient drones, calm male spoken-sung vocal in English, raw warehouse atmosphere, slow mechanical fade}
\benchmarkstyle{18}{Cinematic EDM and future bass, vast and immersive, half-time drop at 140 BPM, atmospheric synth pads with 808 sub and supersaw drops, ethereal female vocal in Mandarin building to a powerful soaring chorus, epic build-drop structure}
\benchmarkstyle{19}{Minimal electro-pop, calm and self-possessed, sparse laid-back groove at 92 BPM, clean muted guitar plucks with finger snaps and a warm synth bass, cool conversational male vocal in Mandarin with light falsetto, intentional space}
\benchmarkstyle{20}{classic disco, glamorous and euphoric, 120 bpm, b minor, steady four-on-the-floor 4/4 groove, octave electric bass, sweeping orchestral strings, wah-wah rhythm guitar, bright brass accents, handclaps, open hi-hat, sparkling analog synth, radiant female lead vocal in mandarin, layered group harmonies, tension-building pre-chorus, extended dance outro, polished live-band feel}
\benchmarkfamily{Rock and punk}
\benchmarkstyle{21}{Hard rock, angry and defiant, 140 BPM driving 4/4, distorted electric guitar riffs and pounding drums, raspy aggressive male vocal in Mandarin}
\benchmarkstyle{22}{Driving punk rock, rebellious and fiery, 180 BPM straight 4/4, distorted electric guitar riffs and slamming drums, raspy shouted male vocal in Mandarin, raw garage energy with a shout-along chorus}
\benchmarkstyle{23}{Alternative rock with a post-punk edge, raw and brooding, 92 BPM, snarling bass with angular distorted guitar riffs and punchy live drums, raspy British male vocal in English, building to a crescendo of swirling guitars}
\benchmarkstyle{24}{Classic Chinese rock, angry and resolute, straight 4/4 at 116 BPM, clean arpeggios building to distorted power chords, raspy male vocal in Mandarin exploding into a full-throated belt, driving rhythm section and guitar solo}
\benchmarkstyle{25}{Alternative rock and pop punk, angry and defiant, driving punk drums at 148 BPM, palm-muted power chords opening into wide-open distortion, edgy female vocal in Mandarin moving from conversational to explosive}
\benchmarkfamily{Country}
\benchmarkstyle{26}{Country ballad, warm and cozy, 80 BPM, acoustic guitar, mandolin and soft pedal steel, warm baritone male vocal in Mandarin, homey feel}
\benchmarkstyle{27}{Country pop, warm and sweet, 84 BPM, strummed acoustic guitar with gentle swing feel on brushed drums, bright clear female vocal in Mandarin}
\benchmarkstyle{28}{Country pop, hopeful and romantic, 86 BPM, fingerpicked acoustic guitar with a gentle swing feel, warm upbeat male vocal in Mandarin}
\benchmarkstyle{29}{Country waltz, warm and nostalgic, gentle 3/4 at 88 BPM, fiddle and acoustic guitar over upright bass, warm earthy alto female vocal in Mandarin, harvest barn dance feel}
\benchmarkstyle{30}{Country pop narrative, warm and nostalgic with forward motion, straight 4/4 at 100 BPM, banjo and fiddle over bright acoustic strumming, clear female vocal in Mandarin with a warm belt in the chorus}
\benchmarkfamily{Jazz}
\benchmarkstyle{31}{vocal jazz, relaxing and gentle, soft piano with brushed drums and upright bass, slow 4/4 swing feel around 72 BPM, breathy warm female vocal in Mandarin}
\benchmarkstyle{32}{vocal jazz, playful and bright, walking acoustic double bass with brushed drums, swinging swung-eighths feel around 120 BPM, light airy female vocal in Mandarin}
\benchmarkstyle{33}{Vintage jazz, warm and slightly noir, relaxed swing groove at 72 BPM, brushed drums and walking upright bass with a muted trumpet, breathy husky alto vocal in Mandarin with behind-the-beat phrasing}
\benchmarkstyle{34}{Vintage jazz pop, tender and romantic, light swing at 84 BPM, grand piano and acoustic bass with a clarinet solo, light airy soprano vocal in Mandarin with gentle vibrato}
\benchmarkfamily{R\&B and neo-soul}
\benchmarkstyle{35}{Smooth neo-soul R\&B, lonely and yearning, 90 BPM laid-back groove, warm electric piano and mellow bass, soulful male vocal in Mandarin with soft melisma, brushy drums and lush backing harmonies}
\benchmarkstyle{36}{Neo soul R\&B, restless and drowsy, 72 BPM, mellow electric piano and laid-back hip-hop beat, sleepy breathy female vocal in Mandarin, soft backing harmonies}
\benchmarkstyle{37}{contemporary R\&B, melancholy and smooth, electric piano with relaxed backbeat and soft bass, mid-tempo 4/4 groove around 82 BPM, soulful warm male vocal with light runs in Mandarin}
\benchmarkstyle{38}{Mandarin R\&B and neo-soul, warm and tender, relaxed mid-tempo groove at 80 BPM, Rhodes piano with finger snaps and a warm analog bass, smooth soulful tenor vocal in Mandarin with melismatic runs and controlled falsetto}
\benchmarkfamily{Funk}
\benchmarkstyle{39}{modern funk, confident and playful, 112 bpm, e minor, syncopated 4/4 pocket, slap electric bass, muted sixteenth-note rhythm guitar, clavinet, punchy horn stabs, crisp live drums, confident male lead vocal in mandarin, call-and-response backing vocals, short bass and guitar breakdown, tight dry production, energetic live-band interaction}
\benchmarkfamily{Reggae}
\benchmarkstyle{40}{Roots reggae, carefree and breezy, 78 BPM laid-back offbeat skank, warm rhythmic guitar and deep bass, relaxed male vocal in Mandarin, gentle brass accent}
\benchmarkfamily{Ambient and New Age}
\benchmarkstyle{41}{New Age acoustic, serene and nostalgic, 66 BPM, gentle fingerpicked acoustic guitar and ethereal pad, soft airy female vocal in Mandarin}
\benchmarkstyle{42}{Serene new-age ambient meditation, peaceful and grounded, 66 BPM slow ambient drift, warm acoustic guitar over soft pad washes, ethereal female vocal in Mandarin, breath-like space and gentle reverb}
\benchmarkfamily{Hip-hop}
\benchmarkstyle{43}{Chinese-style hip-hop with trap production, grounded and reflective, hard-hitting rhythm at 140 BPM, 808 bass with erhu and guzheng samples, precise commanding Mandarin rap flow with a double-time section}
\benchmarkstyle{44}{Dark cinematic hip-hop, noir and brooding, sparse heavy 808 at 76 BPM, atmospheric strings with a low drone and muted piano, low menacing baritone rap in Mandarin with whispered sections, gothic rainy atmosphere}
\benchmarkfamily{Metal}
\benchmarkstyle{45}{Kawaii metal, playful and theatrical, 160 BPM, driving power metal guitar riffs with bright synth leads and punchy double-bass drums, energetic female vocal with call-and-response chants in English and Japanese, humorous anime-inspired energy}
\benchmarkfamily{Tango}
\benchmarkstyle{46}{tango, playful and theatrical, bandoneon with staccato strings and walking double bass, steady 2/4 tango rhythm around 112 BPM, bright characterful female vocal in Mandarin}
\benchmarkfamily{Classical choral}
\benchmarkstyle{47}{modern classical choral, solemn and restrained, 58 bpm, e minor, free-meter cluster opening, slow 4/4 pulse, female soloist, 16-24 voice satb chamber choir in mandarin, strings, french horn, harp, bass drum, glockenspiel, contrapuntal imitation, straight-tone attacks, gentle natural vibrato, staggered vocal fade-out}
\benchmarkfamily{World fusion}
\benchmarkstyle{48}{mongolian-inspired world fusion, vast and nomadic, 96 bpm, d dorian, 5/4 intro into 4/4, morin khuur, frame drum, bass drum, acoustic guitar, wind ambience, open male lead vocal in mandarin, low throat-singing, group chants, wide interval leaps, sustained notes, improvised morin khuur bridge}
\benchmarkstyle{49}{afro-latin tropical world fusion, bright and celebratory, 106 bpm, a major, 4/4 clave groove, nylon guitar, congas, shakers, timbales, marimba, brass, rounded electric bass, bright female lead in mandarin, male call-and-response, group chorus, live percussion break, organic ensemble feel, no edm drop}
\endgroup

\section{Reconstruction Protocol}
\label{app:reconstruction}

\paragraph{Track selection.}
The evaluation set includes fixed validation recordings and additional tracks selected with a fixed random seed. The additional sources are stereo, have a sample rate of at least 44.1~kHz and a bitrate of at least 180~kbps, and run for 90--300~s. In at least two of three 10~s windows, the power in the 16--20~kHz band is at least $-50$~dB relative to the 0--20~kHz power. The selection uses only the source files and their metadata.

\paragraph{Renderer settings.}
We use the published MuQ and MuCodec encoders for the MuCodec baseline. We train a separate DiT1 for each codec, using the same 1B configuration and audio training set. Each renderer is conditioned on tokens from its corresponding codec. The capacity-matched MuCodec renderer replaces the smaller native renderer. For DoMT, both stages use EMA weights and Euler integration, with BF16 for DiT1 and FP32 for DiT2. DiT2 refines the same first-stage latent used in the DoMT + DiT1 condition. All runs use a guidance scale of 1.0 and produce 48~kHz stereo floating-point waveforms. The two DoMT conditions share the FP32 YuE2 waveform decoder~\cite{yue2}.

\paragraph{Spectral metrics.}
We resample to 48~kHz and downmix to mono. Log-Mel and log-STFT metrics use a 2,048-point Hann FFT, a 512-sample hop, an 80~dB dynamic range, and a separate peak reference for each waveform. The log-Mel representation applies 128 Slaney Mel filters to the magnitude spectrogram, followed by $10\log_{10}$. We compute MAE and RMSE on the common time--frequency region. Log-STFT cosine is averaged across frames after computing the cosine over frequency bins at each aligned frame. MR-STFT distance uses the spectral convergence and natural-log magnitude $L_1$ terms at FFT sizes of 512, 1,024, and 2,048~\cite{parallelwavegan}. Frequency-band error is the absolute difference in accumulated band power in dB. The 8--20~kHz aggregate averages errors over the 8--12, 12--16, and 16--20~kHz bands.

\paragraph{Scoring and aggregation.}
For each track, we crop the reference and all system outputs to the shortest of their durations, starting at time zero. We score the cropped audio at its original gain and alignment. For WavLM cosine similarity, we extract Base+ convolutional features from 30~s chunks of 16~kHz mono audio~\cite{wavlm}. We average the scores across tracks, giving each track equal weight.